\RequirePackage{fix-cm}
\documentclass[twocolumn,epjc3]{svjour3}
\smartqed
\usepackage{amsmath,amssymb,booktabs,graphicx,xcolor,cite}
\usepackage[colorlinks=true,linkcolor=blue,citecolor=blue,urlcolor=blue]{hyperref}
\journalname{Eur. Phys. J. C}
\newif\ifpreprint
\preprinttrue
\ifpreprint\renewcommand{\makeheadbox}{}\fi
\newcommand{\dd}{\mathrm{d}}
\newcommand{\ii}{\mathrm{i}}
\newcommand{\ee}{\mathrm{e}}
\newcommand{\kk}{\mathbf{k}}
\newcommand{\rr}{\mathbf{r}}
\newcommand{\qq}{\mathbf{q}}
\newcommand{\Rea}{\operatorname{Re}}
\newcommand{\Ima}{\operatorname{Im}}

\begin{document}

\title{Coulomb and strong interactions in femtoscopy: a Fourier-space calculation for identical and non-identical pairs}
\author{M\'arton Nagy\thanksref{addr1} \and Fanni Fejes\thanksref{addr1} \and D\'aniel Kincses\thanksref{addr1} \and M\'at\'e Csan\'ad\thanksref{e1,addr1}}
\thankstext{e1}{e-mail: csanad@elte.hu}
\institute{E\"otv\"os Lor\'and University, Institute of Physics and Astronomy, P\'azm\'any P\'eter s\'et\'any 1/A, H-1117 Budapest, Hungary\label{addr1}}
\titlerunning{Coulomb and strong interactions in femtoscopy}
\authorrunning{M.~Nagy et al.}
\date{\ifpreprint\else Received: date / Accepted: date\fi}
\maketitle

\begin{abstract}
Femtoscopic correlations are used to measure the particle-emitting source and to study the strong interaction between hadrons. Bose--Einstein correlations of identical pions and charged hadrons are usually described well by L\'evy-stable sources, but analyses of the strong interaction nearly always assume a Gaussian source. In this paper, we give the two-particle femtoscopic correlation function with Coulomb and $s$-wave strong final-state interactions for L\'evy-stable sources. The result holds for identical and non-identical pairs, for charged and neutral pairs, and for several spin channels; a single extra term adds pairs that come from a charge-exchange partner state. The correlation function contains four master integrals. We write each of them as a one-dimensional integral of the Fourier transform of the source times a kernel, and the kernels depend only on the relative momentum and the Sommerfeld parameter.
For neutral pairs the kernels are elementary, and for Gaussian sources the result reduces to the Lednick\'y--Lyuboshitz formula. The Fourier-space evaluation agrees with an independent coordinate-space calculation to within $2\times10^{-4}$ in the correlation function. For $pp$ pairs we also compare with exact solutions for two nuclear potentials that have the same scattering length and effective range. The finite-range correction, which uses the source density at the origin, reproduces the peak of the strong-interaction part of the correlation function to within 5\% if the L\'evy scale is above a limit. This limit grows from $1.7$~fm for $\alpha=2$ to $4.3$~fm for $\alpha=1$.
We also provide a ready-to-use software package.
\keywords{femtoscopy \and final-state interactions \and L\'evy sources \and two-particle correlations}
\end{abstract}

\section{Introduction}\label{sec:intro}
In femtoscopy, the two-particle correlation function is the pair source folded with the squared pair wave function, which contains quantum statistics and the final-state interactions: the Coulomb interaction for charged pairs and the strong interaction. Femtoscopy is therefore also a tool to study the strong interaction between hadrons, including pairs of unstable hadrons for which scattering experiments are difficult or impossible. Correlation functions of such pairs have been measured in Au+Au collisions at RHIC \cite{STAR:2005rpl,STAR:2014dcy,STAR:2015kha,STAR:2018uho,STAR:2024zvj,STAR:2025jwe}, in Pb+Pb collisions at the LHC \cite{ALICE:2015hvw,ALICE:2019igo,ALICE:2020wvi,ALICE:2021szj,CMS:2023jjt,ALICE:2025wuy,ALICE:2026pxr}, and in $pp$ and $p$+Pb collisions at the LHC \cite{ALICE:2018ysd,ALICE:2019hdt,ALICE:2019eol,ALICE:2019gcn,ALICE:2020mfd,ALICE:2021cpv,ALICE:2022enj,ALICE:2023wjz,ALICE:2024bhk,ALICE:2025kma,ALICE:2025plu}. They are usually used to determine either the source size for a known interaction or the scattering parameters of the pair, and nearly all of these analyses use Gaussian or Gaussian-based sources. Bose--Einstein correlations of identical pions and charged hadrons, on the other hand, are usually described well by L\'evy-stable sources with indices $\alpha$ between about 1 and 2 \cite{PHENIX:2017ino,NA61SHINE:2023qzr,CMS:2023xyd}. L\'evy-stable sources contain the Gaussian as the special case $\alpha=2$ and have power-law tails for $\alpha<2$. With the results of this paper, these analyses can use L\'evy sources, and so they can test how the extracted parameters depend on the shape of the source.

In our previous work~\cite{Kincses:2019rug}, we calculated the correlation function for L\'evy sources with Coulomb and $s$-wave strong final-state interactions. We wrote it in terms of four master integrals and evaluated them in coordinate space. We also found that the strong interaction can change the correlation function noticeably even for pion pairs. In Refs.~\cite{Nagy:2023zbg,Nagy:2026fft}, we turned the two Coulomb integrals into one-dimensional Fourier-space integrals, first for spherical and then for non-spherical sources.

The structure of this paper is as follows. We complete the Fourier-space method in three steps. First, in Section~\ref{sec:formalism}, we extend the formalism to general pairs: identical and non-identical particles, repulsive, attractive and vanishing Coulomb interaction, several spin channels, and charge exchange. Second, in Section~\ref{sec:fourier}, we give the Fourier-space kernels of the two strong-interaction integrals, and in Section~\ref{sec:pairs} the channel decomposition for common pairs. Third, in Section~\ref{sec:validation}, we validate the result against an independent coordinate-space calculation and determine where the finite-range correction can be trusted. Section~\ref{sec:summary} summarizes our results and gives an outlook. We state results only; their derivations are given in Ref.~\cite{Derivations}. We implemented the method in a ready-to-use software package \cite{SCFcode}.

\section{The correlation function for a general pair}\label{sec:formalism}
We use $\hbar=c=1$. This section first fixes the kinematics and the source, then gives the correlation function and the assumptions it rests on.

\paragraph{Kinematics.}
Particles 1 and 2 have masses $m_1,m_2$ and charges $z_1,z_2$ (in units of $e$). In the pair rest frame (PCMS) the relative momentum is $\kk=\mathbf p_1=-\mathbf p_2$, with $k\equiv k^\ast=|\kk|$ (equal to $q_{\rm inv}/2$ for equal masses), and the relative coordinate is $\rr=\mathbf x_1-\mathbf x_2$. With the reduced mass $\mu=m_1m_2/(m_1+m_2)$, the Bohr radius and the Sommerfeld parameter are
\begin{equation}
a_B=\frac{1}{z_1z_2\,\alpha_{\rm em}\,\mu},\qquad \eta=\frac{1}{k\,a_B}.
\label{eq:aB}
\end{equation}
Thus $\eta>0$ for repulsive pairs, $\eta<0$ for attractive pairs, and $\eta=0$ ($1/a_B=0$) for pairs with a neutral particle.
The Gamow factor is
\begin{equation}
A_c(\eta)=\frac{2\pi\eta}{\ee^{2\pi\eta}-1}.
\label{eq:Ac}
\end{equation}

\paragraph{Source.}
The source $D(\rr)$ is the normalised distribution of the relative coordinate in the PCMS. For non-identical particles it need not be symmetric under $\rr\to-\rr$. Its Fourier transform is $f(\qq)=\int\dd^3r\,D(\rr)\,\ee^{-\ii\qq\cdot\rr}$, and $f_s(q)$ denotes the average of $f(\qq)$ over the direction of $\qq$. A spherical L\'evy source of scale $R$ and index $0<\alpha\le2$ has
\begin{equation}
f_s(q)=\ee^{-(qR)^\alpha},\qquad D(\mathbf 0)=\frac{\Gamma(3/\alpha)}{2\pi^2\alpha R^3}.
\label{eq:levy}
\end{equation}
With this convention, non-interacting identical bosons have $C(k)=1+\lambda\,\ee^{-(2kR)^\alpha}$, and $\alpha=2$ is a Gaussian, $D(\rr)\propto\ee^{-r^2/(4R^2)}$. For non-identical particles emitted independently, with single-particle transforms $\ee^{-(qR_i)^\alpha/2}$, the pair source is Eq.~\eqref{eq:levy} with $R^\alpha=\frac12(R_1^\alpha+R_2^\alpha)$. If the two particles have different L\'evy indices $\alpha_1$ and $\alpha_2$, the pair source is not a L\'evy distribution, but its transform is still known,
\begin{equation}
f_s(q)=\exp\Big\{-\frac12\big[(qR_1)^{\alpha_1}+(qR_2)^{\alpha_2}\big]\Big\}.
\label{eq:twoalpha}
\end{equation}
For this and any other source, $D(\mathbf 0)$ can be computed from $f_s$, because the inverse Fourier transform at $\rr=\mathbf 0$ contains only the angular average of $f(\qq)$:
\begin{equation}
D(\mathbf 0)=\int\frac{\dd^3q}{(2\pi)^3}\,f(\qq)=\frac{1}{2\pi^2}\int_0^\infty\dd q\,q^2f_s(q).
\label{eq:D0}
\end{equation}
For $f_s(q)=\ee^{-(qR)^\alpha}$, the substitution $t=(qR)^\alpha$ gives $\int_0^\infty\dd q\,q^2\ee^{-(qR)^\alpha}=\Gamma(3/\alpha)/(\alpha R^3)$, which reproduces $D(\mathbf 0)$ in Eq.~\eqref{eq:levy}. Assume that the source is a spherical L\'evy distribution in the longitudinally comoving system (LCMS), that the two particles are emitted at the same LCMS time, and that the pair moves with transverse velocity $\beta_T$. Then, as we showed in Ref.~\cite{Nagy:2026fft}, the PCMS source is
\begin{equation}
\begin{gathered}
f_s(q)=\int_0^1\dd y\,\exp\!\Big[-(qR)^\alpha\Big(1+\frac{\beta_T^2y^2}{1-\beta_T^2}\Big)^{\alpha/2}\Big],\\
D(\mathbf 0)=\sqrt{1-\beta_T^2}\;\frac{\Gamma(3/\alpha)}{2\pi^2\alpha R^3}.
\end{gathered}
\label{eq:boost}
\end{equation}
A nonzero relative emission time $\Delta t$ in the LCMS adds $-\gamma_T\beta_T\Delta t$ to the out component of $\rr$ in the PCMS, where $\gamma_T=(1-\beta_T^2)^{-1/2}$. Eq.~\eqref{eq:boost} does not include this term. Even for $\Delta t=0$, the two emission times differ in the PCMS by $\Delta t^*=-\gamma_T\beta_T r_{\rm out}$. As usual, we evaluate the stationary pair wave function at the relative position of the two emission points in the PCMS (equal-time approximation).
We give the correlation function averaged over the direction of $\kk$, $C(k)$. It depends on the source only through $f_s(q)$ and $D(\mathbf 0)$. This is exact, also for non-spherical sources.

\paragraph{Channels.}
The pair is described by spin channels $c$ with weights $\rho_c$, $\sum_c\rho_c=1$. For identical particles each channel has a spatial exchange symmetry $s_c=\pm1$, and the exchange weight is $\varepsilon=\sum_c\rho_cs_c$; for non-identical particles $\varepsilon=0$. Each channel either has an $s$-wave strong interaction, described by a function $K_c(k)$ given below, or none. The channels used in this paper are listed in Section~\ref{sec:pairs}.

\paragraph{Correlation function.}
With the intercept parameter $\lambda$, the direction-averaged correlation function is
\begin{equation}
\begin{split}
C(k)={}&1-\lambda+\lambda\Big\{A_c\big[I_1+\varepsilon I_2\big]\\
&+\sum_c\rho_c\,g_c\Big[2k\,A_c\,\Rea\!\big(\ii\,\Gamma(1-\ii\eta)f_c^*I_4\big)\\
&\qquad+2k^2\ee^{\pi\eta}A_c^2|f_c|^2I_3\\
&\qquad-\pi D(\mathbf 0)A_c|f_c|^2\,\Rea d_{0,c}\Big]\Big\},
\end{split}
\label{eq:master}
\end{equation}
where $g_c=2$ for non-identical particles, $g_c=4$ for identical particles with $s_c=+1$, and $g_c=0$ for $s_c=-1$; a channel without strong interaction does not contribute to the sum.
The four master integrals are
\begin{equation}
\begin{aligned}
I_1={}&\int\!\dd^3r\,D(\rr)\,\big|M\big(1-\ii\eta,1,\ii(kr+\kk\cdot\rr)\big)\big|^2,\\
I_2={}&\int\!\dd^3r\,D(\rr)\,M\big(1-\ii\eta,1,\ii(kr+\kk\cdot\rr)\big)\\
&\times M^*\big(1-\ii\eta,1,\ii(kr-\kk\cdot\rr)\big),\\
I_3={}&\int\!\dd^3r\,D(\rr)\,\big|U(1-\ii\eta,2,2\ii kr)\big|^2,\\
I_4={}&\int\!\dd^3r\,D(\rr)\,U(1-\ii\eta,2,2\ii kr)\\
&\times M^*\big(1-\ii\eta,1,\ii(kr+\kk\cdot\rr)\big),
\end{aligned}
\label{eq:Idef}
\end{equation}
where $M$ is Kummer's function, $U$ is Tricomi's function, and the star denotes complex conjugation.
The Coulomb-modified $s$-wave amplitude of channel $c$ is
\begin{equation}
f_c(k)=\Big[K_c(k)-\frac{2}{a_B}\big(\Rea\psi(1+\ii\eta)-\ln|\eta|\big)-\ii kA_c\Big]^{-1},
\label{eq:fc}
\end{equation}
where $\psi$ is the digamma function; for $\eta=0$ the term with $1/a_B$ is absent. In the effective-range expansion, $K_c=1/f_{0,c}+\frac12d_{0,c}k^2$, with the sign convention in which $f_0>0$ for the attractive $pp$ singlet interaction. Complex $f_{0,c}$ and $d_{0,c}$ describe absorption into other channels; for a neutral pair with real $d_0$, $|S|\le1$ requires $\Ima f_0\ge0$. Any other $s$-wave amplitude $f_{\rm str}(k)$ given without the Coulomb interaction enters through $K_c=1/f_{\rm str}+\ii k$, which gives $f_c=f_{\rm str}$ for $\eta=0$. An example is the Flatt\'e form of a resonance of mass $m_R$ coupled to the pair (coupling $\gamma_1$) and to a second channel with momentum $k_2$ (coupling $\gamma_2$),
\begin{equation}
K_c=\frac{m_R^2-s-\ii\gamma_2k_2}{\gamma_1},
\label{eq:flatte}
\end{equation}
where $s$ is the squared pair invariant mass and $k_2=\ii|k_2|$ below the threshold of the second channel.

The last term in Eq.~\eqref{eq:master} is the finite-range correction. For a real, energy-independent short-range potential, this term is
\begin{equation*}
-2\pi D(\mathbf 0)A_c|f_c|^2\,\frac{\dd K_c}{\dd(k^2)},
\end{equation*}
and with the effective-range expansion and real $d_{0,c}$ this gives the form in Eq.~\eqref{eq:master}. For complex $d_{0,c}$ we use $\Rea d_{0,c}$. For an energy-dependent $K_c$, such as the Flatt\'e form, the derivation does not apply. We do not derive these two cases; they are approximations. For a Gaussian source, the term is the finite-range term of Lednick\'y and Lyuboshitz \cite{Lednicky:1981su}.

\paragraph{Assumptions.}
Equation~\eqref{eq:master} rests on four assumptions. (i) The correlation function is the source-weighted squared wave function, and a fraction $1-\lambda$ of the pairs is not correlated. In a core--halo picture, $\lambda$ is the product of the core fractions of the two particle species (the square of one core fraction for identical particles). (ii) The strong interaction acts only in the $s$-wave and has a short range $r_s$. The Coulomb interaction is included exactly in all partial waves, and the relative motion is non-relativistic, with reduced mass $\mu$. (iii) The wave function outside the range of the strong interaction is used at all $r$. The finite-range term corrects for this, with the approximation $D_s(r)\approx D(\mathbf 0)$ for $r<r_s$, where $D_s$ is the angular average of $D$. (iv) The spin channels add incoherently. For unpolarised particles this is exact if the interaction conserves the total spin.

The $I_3$ term enters Eq.~\eqref{eq:master} with a plus sign, as it must, because $I_3$ is positive (Eq.~\eqref{eq:Idef}) and multiplies $|f_c|^2$. The comparison with an independent coordinate-space calculation in Section~\ref{sec:validation} confirms this sign.\footnote{In Eq.~(38) of our earlier paper~\cite{Kincses:2019rug}, this term has a minus sign; this is a misprint.}

\section{Fourier-space form of the master integrals}\label{sec:fourier}
Above we have written the correlation function in terms of four master integrals, Eq.~\eqref{eq:Idef}. In this section, we give each of them as a one-dimensional integral of $f_s$ times a kernel that depends only on $\eta$ and on $\xi=q/(2k)$. We map $q\in[0,2k]$ to $x\in[0,1]$ by $q=2kx$, and $q\in[2k,\infty)$ to $x\in[0,1]$ by $q=2k/x$, and write
\begin{equation}
\begin{split}
\mathcal{T}[W]&\equiv\int_0^1\dd x\,\Big[x\,f_s(2kx)\,W(\eta,x)\\
&\qquad+\frac{1}{x^3}\,f_s\Big(\frac{2k}{x}\Big)\,W\Big(\eta,\frac{1}{x}\Big)\Big]\\
&=\frac{1}{4k^2}\int_0^\infty\dd q\,q\,f_s(q)\,W\Big(\eta,\frac{q}{2k}\Big).
\end{split}
\label{eq:T}
\end{equation}

\paragraph{Coulomb integrals.}
For $\eta>0$, our previous work~\cite{Nagy:2023zbg} gives, with $F_+(z)={}_2F_1(\ii\eta,1+\ii\eta;1;z)$,
\begin{align}
I_1&=1-\frac{2}{\pi}\int_0^1\frac{\dd x}{x}\,\Ima\Big[\big(f_s(2kx)-1\big)\nonumber\\
&\qquad\times\Big(1+\frac1x\Big)^{2\ii\eta}F_+\Big(\frac1{x^2}-\ii0\Big)\nonumber\\
&\qquad+\big(f_s(\tfrac{2k}{x})-1\big)(1+x)^{2\ii\eta}F_+(x^2-\ii0)\Big],
\label{eq:I1}\\
I_2&=f_s(2k)-\frac{2}{\pi}\int_0^1\dd x\,\frac{\sin\!\big(\eta\ln\frac{1+x}{1-x}\big)}{x(1-x^2)}\nonumber\\
&\qquad\times\Big[f_s\Big(\frac{2k}{x}\Big)-f_s(2k)\nonumber\\
&\qquad\quad-x^2\ee^{\pi\eta}\big(f_s(2kx)-f_s(2k)\big)\Big].
\label{eq:I2}
\end{align}
$I_2$ is needed only for identical particles, which have $\eta\ge0$. Eq.~\eqref{eq:I1} also holds for $\eta<0$: both of its sides are analytic functions of $\eta$ in the strip $|\Ima\eta|<\frac12$, so the result for $\eta>0$ extends to $\eta<0$. We also check this case numerically in Section~\ref{sec:validation}.

\paragraph{Strong-interaction integrals.}
For either sign of $\eta$,
\begin{equation}
\begin{gathered}
I_3=\mathcal T[W_3],\\
W_3(\eta,\xi)=\frac{2\ee^{-\pi\eta}}{\pi}\int_0^{\pi/2}\dd\theta\;\mathcal Q_\eta(\xi\tan\theta),\\
\mathcal Q_\eta(p)=\ee^{2\eta\arctan p}\;{}_2F_1\Big(-\ii\eta,\ii\eta;1;\frac{p^2}{1+p^2}\Big),
\end{gathered}
\label{eq:I3}
\end{equation}
where $\mathcal Q_\eta$ is the function that appears in the Laplace representation of the squared $s$-wave Coulomb functions in Ref.~\cite{Brune:2018};
and
\begin{equation}
I_4=\frac{\ii}{\pi\,\Gamma(1-\ii\eta)}\,\mathcal T[W_4],
\label{eq:I4}
\end{equation}
\begin{equation}
\begin{split}
W_4(\eta,\xi)={}&-2\int_0^1\dd v\,\frac{\cos[\eta\,\Lambda_\xi(v)]}{\big(1+(\xi-1)v\big)(1+\xi v)}\\
&-\frac{A_c}{\xi^2}\Big(1+\frac1\xi\Big)^{2\ii\eta}\\
&\times{}_2F_1\Big(1+\ii\eta,1+\ii\eta;2;\frac1{\xi^2}-\ii0\Big),
\end{split}
\label{eq:W4}
\end{equation}
with $\Lambda_\xi(v)=\ln[1+(\xi-1)v]-\ln[(1-v)(1+\xi v)]$. The integral is real, so the imaginary part of $W_4$ is given in closed form by the second term.

\paragraph{Neutral pairs.}
For $\eta=0$ all kernels are elementary:
\begin{equation}
\begin{gathered}
I_1=1,\qquad I_2=f_s(2k),\qquad I_3=\mathcal T[1],\\
I_4=\frac{\ii}{\pi}\,\mathcal T[W_4^{(0)}],\\
W_4^{(0)}(\xi)=\ln\Big|\frac{1-\xi}{1+\xi}\Big|+\ii\pi\,\Theta(1-\xi).
\end{gathered}
\label{eq:eta0}
\end{equation}
For a Gaussian source, $f_s(q)=\ee^{-q^2R^2}$, and one channel with weight $\rho$ and amplitude $f$, Eqs.~\eqref{eq:master} and \eqref{eq:eta0} give, with $\zeta=2kR$,
\begin{equation}
\begin{split}
\frac{C(k)-1+\lambda}{\lambda}={}&1+\varepsilon\,\ee^{-\zeta^2}
+\frac{\rho g}{2}\Big[\frac{|f|^2}{2R^2}\Big(1-\frac{d_0}{2\sqrt\pi R}\Big)\\
+&\frac{2\Rea f}{\sqrt\pi R}\,\frac{\operatorname{Daw}(\zeta)}{\zeta}
-\frac{\Ima f}{R}\,\frac{1-\ee^{-\zeta^2}}{\zeta}\Big],
\end{split}
\label{eq:LL}
\end{equation}
where $\operatorname{Daw}(\zeta)=\ee^{-\zeta^2}\int_0^\zeta\ee^{t^2}\dd t$ is Dawson's function. This is the Lednick\'y--Lyuboshitz formula \cite{Lednicky:1981su}. For a non-identical pair with one channel, $\rho g/2=1$; for $\Lambda\Lambda$, $\varepsilon=-\frac12$ and $\rho g/2=\frac12$.

\paragraph{Evaluation.}
The kernels depend only on $\eta$ and $x$, so for a fixed set of $k$ bins they are tabulated once. After that, each correlation function needs one quadrature over $x$ per bin. The source enters only through $f_s$ and $D(\mathbf 0)$, and the strong interaction only through $f_c$ and $d_{0,c}$. In our implementation \cite{SCFcode}, with 50 bins and 48 quadrature nodes in $x$ on one laptop CPU core, the tabulation takes about 0.06~s for charged pairs and about 0.2~ms for neutral pairs, and one correlation function takes about 0.1~ms. This is fast enough to compute the correlation function directly in each step of a fit.

\begin{figure*}[t]
\centering
\includegraphics[width=\textwidth]{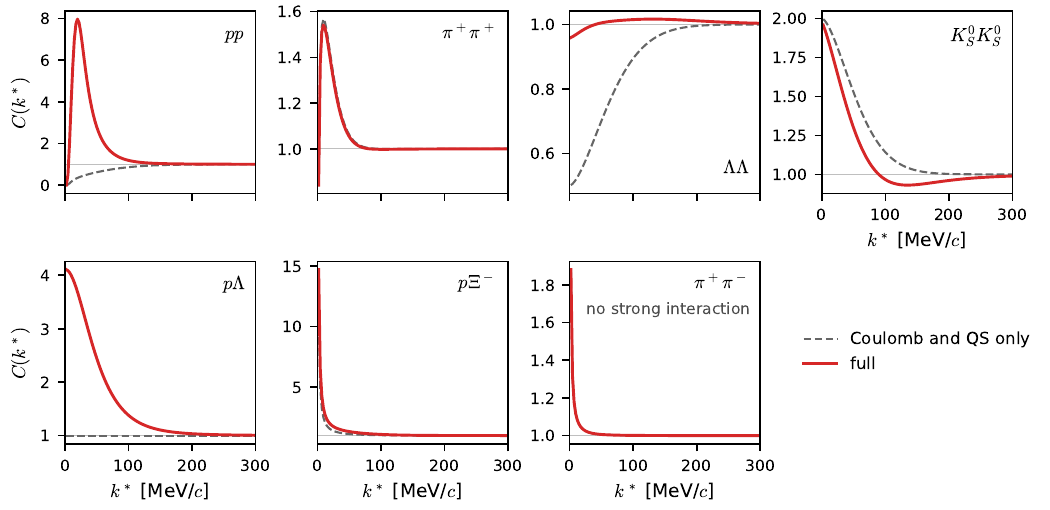}
\caption{Correlation functions ($\lambda=1$, finite-range term switched off) for one pair of each class, with illustrative parameters. Solid: Eq.~\eqref{eq:master}; dashed: Coulomb interaction and quantum statistics only. Sources: L\'evy with $R=1.3$~fm, $\alpha=1.6$ for $pp$, $\Lambda\Lambda$, $p\Lambda$ and $p\Xi^-$; $R=1.5$~fm, $\alpha=1.6$ for $K^0_SK^0_S$; $R=4$~fm, $\alpha=1.4$ for $\pi^+\pi^+$ and $\pi^+\pi^-$. Strong interaction: $pp$, $f_0=7.82$~fm, $d_0=2.77$~fm; $\pi^+\pi^+$, $f_0=-0.06$~fm; $\Lambda\Lambda$, $f_0=0.8$~fm, $d_0=3$~fm; $K^0_SK^0_S$, Flatt\'e form \eqref{eq:flatte} with $m_R=980$~MeV, $\gamma_1=400$~MeV, $\gamma_2=200$~MeV and a $\pi\pi$ second channel, in the $K^0\bar K^0$ half of the pairs (Table~\ref{tab:pairs}); $p\Lambda$, singlet $(f_0,d_0)=(2.88,2.92)$~fm and triplet $(1.66,3.78)$~fm; $p\Xi^-$, elastic and charge-exchange amplitudes ($w=1$) from $(f_0,d_0)=(-1.0+0.6\ii,1.0)$ and $(-0.4,3.0)$~fm for $I=0$ and $1$ in the spin singlet, and $(0.6,2.0)$ and $(0.3,1.5)$~fm in the triplet; $\pi^+\pi^-$, none.}
\label{fig:pairs}
\end{figure*}

\begin{figure*}[t]
\centering
\includegraphics[width=\textwidth]{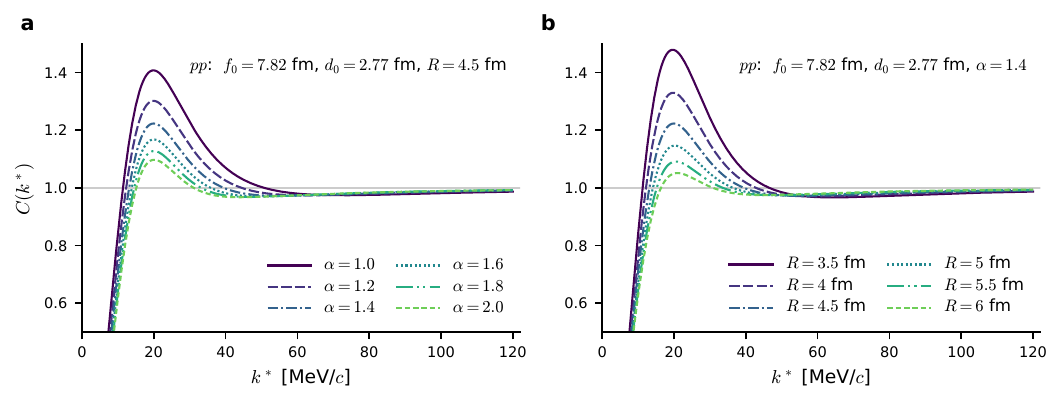}
\caption{$pp$ correlation function from Eq.~\eqref{eq:master} with the finite-range term ($\lambda=1$, $f_0=7.82$~fm, $d_0=2.77$~fm) for L\'evy sources: (a) varying $\alpha$ at $R=4.5$~fm, (b) varying $R$ at $\alpha=1.4$. All sources are above the 5\% limits of Table~\ref{tab:frlimits}.}
\label{fig:alpha}
\end{figure*}

Figure~\ref{fig:pairs} shows one correlation function for each class of pairs. Figure~\ref{fig:alpha} shows, for $pp$, how the correlation function depends on the L\'evy index and scale: at $R=4.5$~fm the peak rises from 1.10 for $\alpha=2$ to 1.41 for $\alpha=1$. All sources in Fig.~\ref{fig:alpha} lie within the validity range of the finite-range term determined in Section~\ref{sec:validation}.

\section{Pairs and channels}\label{sec:pairs}
For each pair, Eq.~\eqref{eq:master} needs the spin channels with their weights and amplitudes. Table~\ref{tab:pairs} lists the pairs for which we give this channel decomposition.
For unpolarised identical particles of spin $j$, a fraction $j/(2j+1)$ of the pairs is in spin states antisymmetric under exchange and $(j+1)/(2j+1)$ in symmetric ones.
Hence $\varepsilon=-1/(2j+1)$ for fermions and $\varepsilon=+1/(2j+1)$ for bosons.
Each channel uses the elastic amplitude $f_c$ of the measured charge state.
For $K^0_SK^0_S$ with equal $K^0$ and $\bar K^0$ yields, all pairs have Bose--Einstein correlations, but only the $K^0\bar K^0$ half interacts strongly in the $s$-wave, through the $f_0(980)$ and $a_0(980)$ resonances, with the amplitude $(f_{f_0}+f_{a_0})/2$ \cite{ALICE:2022K0sK0s}.
Other pairs are defined in the same way from the masses, charges, channels and weights of their particles.

\paragraph{Charge exchange.}
Some pairs can also be produced from a partner charge state through charge exchange, such as $n\bar K^0\to pK^-$, $n\Xi^0\to p\Xi^-$ or $\pi^0\pi^0\leftrightarrow\pi^+\pi^-$. Assume that the partner pairs are emitted from the same source as the measured pairs, with relative rate $w$. Then each spin channel gets an extra term in the bracket of Eq.~\eqref{eq:master},
\begin{equation}
\rho_c\,g_c\,w\,2k^2\ee^{\pi\eta}A_c^2|f_{x,c}|^2\,I_3,
\label{eq:cex}
\end{equation}
where $f_{x,c}$ is the charge-exchange amplitude. This term has no interference part, because the partner pairs have no incoming wave in the measured charge state. We use it with the Coulomb interaction of the measured pair, with equal masses in the two charge states, and without a finite-range term.
Often the amplitudes are given for each isospin $I$, as $f_I$ (each from Eq.~\eqref{eq:fc} with the $K$ function of isospin $I$). Then, in each spin channel, $f_c=(f_{I=0}+f_{I=1})/2$ and $f_{x,c}=(f_{I=1}-f_{I=0})/2$ for $pK^-$ and $p\Xi^-$. For $\pi^+\pi^-$, whose $s$-wave belongs to the symmetrised charge state $(|\pi^+\pi^-\rangle+|\pi^-\pi^+\rangle)/\sqrt2$, $f_c=(2f_{I=0}+f_{I=2})/3$ \cite{Lednicky:2009}; for $\pi^0\pi^0$, $f_c=(f_{I=0}+2f_{I=2})/3$; and for both, $f_{x,c}=\sqrt2(f_{I=2}-f_{I=0})/3$. In all these cases $|f_c|^2+|f_{x,c}|^2=\sum_I\rho_I|f_I|^2$, where $\rho_I$ are the squared Clebsch--Gordan coefficients; for $pK^-$, for example, $|f_c|^2+|f_{x,c}|^2=\frac14\big(|f_{I=0}+f_{I=1}|^2+|f_{I=1}-f_{I=0}|^2\big)=\frac12\big(|f_{I=0}|^2+|f_{I=1}|^2\big)$. The term linear in the amplitude contains only $f_c=\sum_I\rho_If_I$. Hence, for $w=1$, Eqs.~\eqref{eq:master} and \eqref{eq:cex} together give exactly the usual sum over isospin channels, apart from the finite-range term.

\begin{table*}[t]
\centering\small
\caption{Pairs, Bohr radii (Eq.~\eqref{eq:aB} with PDG masses), spin channels with their weights $\rho_c$ (and exchange symmetry $s_c$ for identical particles), partner state of the charge-exchange term, Eq.~\eqref{eq:cex}, and exchange weight $\varepsilon$. For neutral pairs $1/a_B=0$.}
\label{tab:pairs}
\begin{tabular}{@{}llll@{}}\toprule
Pair & $a_B$ (fm) & Channels: $\rho_c$ ($s_c$); charge-exchange partner & $\varepsilon$\\\midrule
$pp$, $\Xi^-\Xi^-$ & $57.640$, $40.918$ & singlet $\frac14$ ($+1$), triplet $\frac34$ ($-1$) & $-\frac12$\\
$\Lambda\Lambda$ & $\infty$ & singlet $\frac14$ ($+1$), triplet $\frac34$ ($-1$) & $-\frac12$\\
$\pi^+\pi^+$, $K^+K^+$ & $387.49$, $109.55$ & $s$-wave $1$ ($+1$) & $1$\\
$K^0_SK^0_S$ & $\infty$ & $K^0\bar K^0$: $\frac12$ ($+1$), $K^0K^0$ and $\bar K^0\bar K^0$: $\frac12$ ($+1$, no strong) & $1$\\
$\pi^0\pi^0$ & $\infty$ & $s$-wave $1$ ($+1$); $\pi^+\pi^-$ & $1$\\\midrule
$p\Lambda$ & $\infty$ & singlet $\frac14$, triplet $\frac34$ & $0$\\
$p\Xi^-$ & $-49.279$ & singlet $\frac14$, triplet $\frac34$; $n\Xi^0$ & $0$\\
$\pi^+\pi^-$ & $-387.49$ & $s$-wave $1$; $\pi^0\pi^0$ & $0$\\
$pK^-$ & $-83.594$ & $s$-wave $1$; $n\bar K^0$ & $0$\\
$pK^+$ & $83.594$ & $s$-wave $1$ & $0$\\\bottomrule
\end{tabular}
\end{table*}

\section{Validation and range of validity}\label{sec:validation}
In this section, we check the results above against calculations that do not use them. We test two things separately: the Fourier-space evaluation of Eq.~\eqref{eq:master}, and the finite-range term within it.

\paragraph{Fourier-space evaluation.}
As a reference, we computed $C(k)$ directly in coordinate space. There, each channel contributes $\rho_c\int\dd^3r\,D\,|\Psi_c|^2$, where $\Psi_c$ is the pair wave function in channel $c$. The reference uses the same wave function model as Eq.~\eqref{eq:master}, and the finite-range term is switched off in both calculations. The reference obtains $M$ by integrating Kummer's equation from the origin and the outgoing Coulomb function by integrating the Coulomb equation inward from large $r$, so it uses none of the Fourier-space results of Section~\ref{sec:fourier}. Table~\ref{tab:validation} shows the largest absolute difference for each tested case. It is below $2\times10^{-4}$ in all cases, including the attractive pairs that test Eq.~\eqref{eq:I1} for $\eta<0$ and the pairs with the charge-exchange term, Eq.~\eqref{eq:cex}. In addition, for a neutral non-identical pair with a Gaussian source ($R=1.5$~fm, $f_0=1.1+0.4\ii$~fm, $d_0=0$), the result agrees with Eq.~\eqref{eq:LL} to within $9\times10^{-5}$ for $4\le k\le300$~MeV/$c$.

These tests use $\alpha=1$ and $2$. For $\alpha<1$, $f_s$ falls off slowly at large $q$, and 48 nodes can be too few at small $kR$: for $\alpha=0.5$, $R=1.5$~fm and $k=5$~MeV/$c$ the neutral $I_3$ comes out 2.9\% too low, while with 128 nodes it is within 0.3\% for $k\ge2$~MeV/$c$. For $\alpha<1$ the convergence in the number of nodes should therefore be checked.

\begin{table}[t]
\centering\small
\caption{Largest absolute difference $|\Delta C|$ between the Fourier-space evaluation (48 quadrature nodes in $x$) and the coordinate-space reference ($\lambda=1$, no finite-range term), at $k=5$, $10$, $20$, $40$, $80$, $150$~MeV/$c$ for Gaussian and at $k=40$, $80$, $150$~MeV/$c$ for Cauchy ($\alpha=1$) sources. Strong parameters in fm: $pp$, $(f_0,d_0)=(7.82,2.77)$; $\pi^+\pi^+$, $f_0=0.5$; $\Lambda\Lambda$, $(0.8,3.0)$; $K^0_SK^0_S$, Flatt\'e as in Fig.~\ref{fig:pairs}; $p\Lambda$, singlet $(2.9,2.9)$, triplet $(1.7,3.8)$; $p\Xi^-$, as in Fig.~\ref{fig:pairs} (Gaussian) or with only the $I=0$ singlet and $I=1$ triplet amplitudes (Cauchy); $\pi^+\pi^-$ and $\pi^0\pi^0$, elastic and charge-exchange amplitudes ($w=1$) from $f_0=0.31$ ($I=0$) and $-0.06$ ($I=2$); $pK^-$, the same from $f_0=-1.70+0.68\ii$ ($I=0$) and $0.37+0.60\ii$ ($I=1$); $pK^+$, $f_0=-0.3$; $d_0=0$ where not given.}
\label{tab:validation}
\begin{tabular}{@{}lccc@{}}\toprule
Pair & Source & $R$ (fm) & $|\Delta C|_{\max}$\\\midrule
$pp$ & Gaussian & 1.5 & $1.7\times10^{-4}$\\
$\pi^+\pi^+$ & Gaussian & 2.0 & $7.2\times10^{-5}$\\
$\Lambda\Lambda$ & Gaussian & 1.2 & $4.1\times10^{-5}$\\
$K^0_SK^0_S$ & Gaussian & 1.5 & $2.0\times10^{-5}$\\
$p\Lambda$ & Gaussian & 1.3 & $1.6\times10^{-4}$\\
$p\Xi^-$ & Gaussian & 1.3 & $6.8\times10^{-5}$\\
$\pi^+\pi^-$ & Gaussian & 3.0 & $5.9\times10^{-6}$\\
$pK^+$ & Gaussian & 1.5 & $6.5\times10^{-6}$\\
$\pi^0\pi^0$ & Gaussian & 2.0 & $9.0\times10^{-6}$\\
$pK^-$ & Gaussian & 1.5 & $1.1\times10^{-4}$\\
$pp$ & Cauchy & 1.5 & $1.0\times10^{-4}$\\
$p\Xi^-$ & Cauchy & 1.5 & $1.4\times10^{-5}$\\\bottomrule
\end{tabular}
\end{table}

\begin{figure*}[t]
\centering
\includegraphics[width=\textwidth]{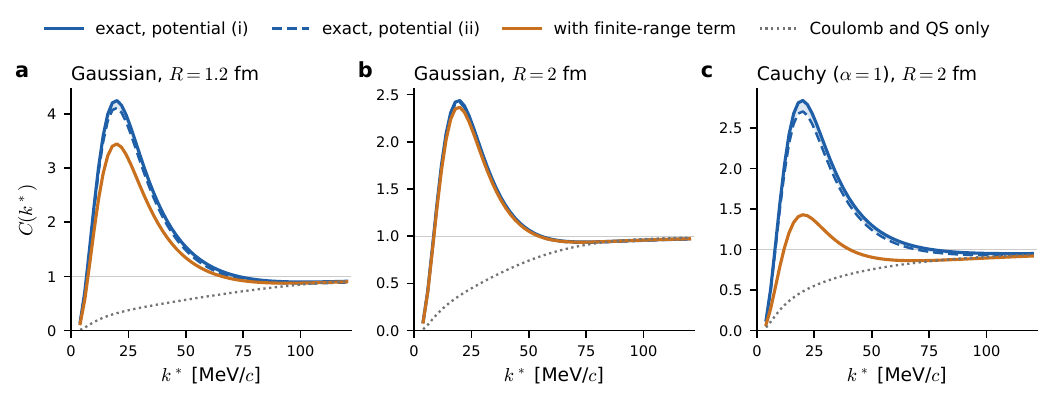}
\caption{$pp$ correlation function ($\lambda=1$, $f_0=7.82$~fm, $d_0=2.77$~fm) for (a) a Gaussian source with $R=1.2$~fm, (b) a Gaussian source with $R=2$~fm and (c) a Cauchy source with $R=2$~fm. Orange: Eq.~\eqref{eq:master} with the finite-range term. Blue: exact wave function for potential (i) (solid) and (ii) (dashed). Dotted: Coulomb interaction and quantum statistics only.}
\label{fig:finiterange}
\end{figure*}

\paragraph{Finite-range term.}
To test the finite-range term, we solved the singlet $s$-wave Schr\"odinger equation for $pp$ with the Coulomb potential plus a nuclear potential $V(r)$, and used the exact wave function inside $r<12$~fm. We used two potentials, both tuned to $f_0=7.82$~fm and $d_0=2.77$~fm: (i) an attractive Gaussian, $V(r)=-V_0\,\ee^{-r^2/b^2}$ with $V_0=28.42$~MeV and $b=1.870$~fm; (ii) a repulsive core plus an attractive Gaussian, $V(r)=V_c\,\ee^{-r^2/b_c^2}-V_0\,\ee^{-r^2/b^2}$ with $V_c=200$~MeV, $b_c=0.820$~fm, $V_0=89.10$~MeV and $b=1.484$~fm.
The difference between the two shows how much the result depends on the shape of the potential, which $f_0$ and $d_0$ do not fix. We compare the strong-interaction part of $C$, that is, $C$ minus its value with the Coulomb interaction and quantum statistics only. Figure~\ref{fig:finiterange} and Table~\ref{tab:finiterange} show this comparison for selected sources. In all these cases Eq.~\eqref{eq:master} underestimates the strong-interaction part, and the error grows quickly for compact sources: for a Gaussian with $R=1.2$~fm the peak of $C$ is too low by 0.7--0.8, for a Cauchy source with $R=2$~fm the strong-interaction part is too small by a factor of 2.3--2.5, and for a Cauchy source with $R=1$~fm the correlation function becomes negative.

To find where the finite-range term can be used, we repeated the comparison for $\alpha=1.0,1.2,\dots,2.0$ and $R$ from 1 to 8~fm. Table~\ref{tab:frlimits} gives, for each $\alpha$, the smallest $R$ above which the error of the strong-interaction part at its peak, relative to the average of the two exact results, is below 5\% and below 10\%. At the 5\% limits the two potentials differ by about 1\%. The exact solutions are joined to the effective-range form beyond $r=12$~fm; this changes their strong-interaction part by less than 0.12\%. If Eq.~\eqref{eq:master} uses the phase shift of each potential instead of the effective-range amplitude, the errors at the 5\% limits change by less than 0.2 percentage points. So the errors come almost entirely from the approximation $D_s(r)\approx D(\mathbf 0)$. The limit increases as $\alpha$ decreases, because at fixed $R$ a smaller $\alpha$ puts more pairs at small $r$: by Eq.~\eqref{eq:levy}, $D(\mathbf 0)R^3$ is $0.022$ for $\alpha=2$ and $0.101$ for $\alpha=1$. Below these limits, the finite-range term should be treated as a systematic uncertainty. Switching it off does not help, because without it the error is similar or larger (Table~\ref{tab:finiterange}). The limits hold for $pp$; for other pairs the error depends on the interaction and can be checked in the same way.

\begin{table*}[t]
\centering\small
\caption{Strong-interaction part of the $pp$ correlation function ($\lambda=1$, $f_0=7.82$~fm, $d_0=2.77$~fm): Eq.~\eqref{eq:master} without and with the finite-range term, and the exact results for potentials (i) and (ii).}
\label{tab:finiterange}
\begin{tabular}{@{}lrrrrrr@{}}\toprule
Source & $k$ (MeV/$c$) & no f.-r.\ term & f.-r.\ term & Eq.~\eqref{eq:master} & exact (i) & exact (ii)\\\midrule
Gaussian, $R=2$~fm & 20 & 3.028 & $-1.036$ & 1.992 & 2.064 & 2.045\\
 & 40 & 1.151 & $-0.490$ & 0.661 & 0.687 & 0.674\\
Gaussian, $R=1.2$~fm & 20 & 7.922 & $-4.796$ & 3.125 & 3.926 & 3.790\\
 & 40 & 3.604 & $-2.268$ & 1.337 & 1.675 & 1.593\\
L\'evy, $R=3$~fm, $\alpha=1.4$ & 20 & 1.710 & $-0.529$ & 1.181 & 1.216 & 1.207\\
Cauchy, $R=2$~fm & 20 & 5.624 & $-4.676$ & 0.948 & 2.359 & 2.223\\
 & 40 & 2.524 & $-2.211$ & 0.313 & 0.947 & 0.870\\
Cauchy, $R=1$~fm & 20 & 21.59 & $-37.41$ & $-15.82$ & 4.360 & 3.654\\\bottomrule
\end{tabular}
\end{table*}

\begin{table}[t]
\centering\small
\caption{Smallest L\'evy scale $R$ (fm) above which Eq.~\eqref{eq:master} with the finite-range term reproduces the strong-interaction part of the $pp$ correlation function at its peak to within 5\% or 10\% ($\lambda=1$, $f_0=7.82$~fm, $d_0=2.77$~fm; reference: average of the exact results for potentials (i) and (ii)).}
\label{tab:frlimits}
\begin{tabular}{@{}lcccccc@{}}\toprule
$\alpha$ & 1.0 & 1.2 & 1.4 & 1.6 & 1.8 & 2.0\\\midrule
5\% & 4.3 & 3.1 & 2.5 & 2.1 & 1.9 & 1.7\\
10\% & 3.5 & 2.5 & 2.0 & 1.7 & 1.6 & 1.4\\\bottomrule
\end{tabular}
\end{table}

\section{Summary and outlook}\label{sec:summary}
In this paper, we have given the femtoscopic correlation function with Coulomb and $s$-wave strong final-state interactions for L\'evy sources, for identical and non-identical, charged and neutral pairs with several spin channels, Eq.~\eqref{eq:master}, and with charge exchange, Eq.~\eqref{eq:cex}. All four master integrals are one-dimensional Fourier-space integrals, Eqs.~\eqref{eq:T}--\eqref{eq:eta0}. Their kernels are tabulated once per momentum bin, so the correlation function is fast enough to be used directly in fits. The evaluation agrees with an independent coordinate-space calculation to within $2\times10^{-4}$. For $pp$, the finite-range term reproduces the strong-interaction part of $C$ at its peak to within 5\% if $R$ exceeds an $\alpha$-dependent limit, from 1.7~fm for $\alpha=2$ to 4.3~fm for $\alpha=1$ (Table~\ref{tab:frlimits}); for smaller sources it should be treated as a systematic uncertainty. Our ready-to-use software package is available at Ref.~\cite{SCFcode}.

We used the correlation function averaged over the direction of $\kk$, which depends only on $f_s$ and $D(\mathbf 0)$, also for non-spherical sources. Three-dimensional analyses, for example in the out-side-long system, need the correlation function as a function of $\kk$ for non-spherical sources. For the Coulomb interaction, we gave this in Ref.~\cite{Nagy:2026fft}. The natural next step is to do the same for the strong interaction. Of the two strong-interaction integrals, $I_3$ depends on the source only through its angular average, for any direction of $\kk$, so we expect that only $I_4$ needs new kernels.

\section*{Acknowledgements}
 This work was supported by the NKFIH grants NKKP ADVANCED 152097 and 2026-4.1.1-MISSZIÓK-2026-00005.

\section*{Declaration of generative AI usage}
During the preparation of this work the authors used Claude (Anthropic) to check derivations, to write and test parts of the code, and to edit the text. The authors reviewed and edited the content as needed and take full responsibility for the content of the published article.

\section*{Code availability}
The code and the scripts that reproduce all figures and tables of this paper, with their output data, are available in the public repository of Ref.~\cite{SCFcode}; the scripts are in its \texttt{paper} folder. The detailed derivations of all results are available on Zenodo \cite{Derivations}.

\end{document}